\documentclass[11pt,a4paper]{article}
\usepackage[T1]{fontenc}
\usepackage{lmodern}
\PassOptionsToPackage{hypertexnames=false}{hyperref}
\usepackage{jheppub}
\usepackage{hyperref} 
\usepackage{amsthm,mathtools,booktabs,enumitem,needspace,microtype,etoolbox}
\apptocmd{\thebibliography}{\setlength{\itemsep}{1.6pt plus .15ex minus .1ex}}{}{}
\usepackage{tikz}
\makeatletter
\renewcommand{\@fpheader}{} 
\makeatother
\renewcommand{\afterLogoSpace}{}
\definecolor{diagramink}{gray}{0}
\hypersetup{pdftitle={Mixed reflection equations and chiral product states},
 pdfauthor={Wentao Zeng and Yifan He},pdfsubject={Singular mixed reflection matrices, the sharp six-site criterion for chiral integrability and the ABJM spin chain},
 pdfproducer={pdfTeK},bookmarksnumbered=true,
 colorlinks=true,linkcolor=blue,citecolor=blue,urlcolor=blue,
 pdfborder={0 0 0}}
\setlist[enumerate]{topsep=4pt,itemsep=1pt,parsep=0pt,leftmargin=2.6em}
\newtheorem{theorem}{Theorem}
\newtheorem{corollary}[theorem]{Corollary}
\newtheorem{lemma}[theorem]{Lemma}
\newtheorem{proposition}[theorem]{Proposition}
\newcommand{\C}{\mathbb C}
\newcommand{\Id}{\mathbf 1}
\newcommand{\bR}{\overline R}
\newcommand{\tK}{\widetilde K}
\newcommand{\btau}{\bar\tau}
\newcommand{\ket}[1]{\lvert #1\rangle}
\newcommand{\cA}{\mathcal A}
\newcommand{\cB}{\mathcal B}
\DeclareMathOperator{\tr}{tr}
\DeclareMathOperator{\rank}{rank}
\DeclareMathOperator{\im}{im}
\DeclareMathOperator{\End}{End}
\DeclareMathOperator{\diag}{diag}
\DeclareMathOperator{\GL}{GL}

\title{Mixed reflection equations and chiral product states}
\author{Wentao Zeng}
\author{and Yifan He}
\affiliation{School of Mathematical Sciences, Capital Normal University, Beijing, China}
\emailAdd{2240502162@cnu.edu.cn}
\emailAdd{2260501029@cnu.edu.cn}
\abstract{%
We classify the numerical solutions of the rational mixed reflection equation
for the alternating \(SU(N)\) spin chain with \(N\geq 3\).
When the two spectral parameters are independent, one of the reflection
matrices must vanish identically.
If the first spectral parameter \(u\) is fixed, nonzero pairs exist only at
\(u=-N/4\) and are of the form
\(K=ab^T\), \(\widetilde K(v)=f(v)aa^T\), and \(b^Ta=0\), where \(f\)
is meromorphic.
In particular, this proves the conjecture of Liu, Bai, Shao and Wu on the
non-invertibility of the auxiliary reflection matrix in the ABJM spin chain.
We further show that the matrices \(K\) obtained in this way give all
homogeneous two-site product states satisfying the chiral transfer-matrix
identity at arbitrary chain length.
These matrices form the minimal nonzero nilpotent orbit of
\(\mathfrak{sl}_N(\mathbb C)\).
The classification follows from the six-site identity at zero spectral
parameter alone, whereas the two- and four-site identities remain
insufficient even when imposed at all spectral values.
We also derive the corresponding transfer-matrix eigenvalues for arbitrary
\(N\) and chain length.}
\makeatletter
\hypersetup{pdfkeywords={\@keywords}}
\patchcmd{\maketitle}{\@keywords\afterKeywordsSpace}
  {{\raggedright\@keywords\par}\afterKeywordsSpace}{}{}
\makeatother
\begin{document}
\maketitle

\section{Introduction}\label{sec:1}

Can a nonzero soliton-preserving (SP) reflection matrix be paired with an invertible soliton-non-preserving (SNP) matrix? In an SP reflection a soliton returns as a soliton. In an SNP reflection it returns as an antisoliton, in the dual representation. Liu, Bai, Shao and Wu~\cite{LiuBaiShaoWu} conjectured that no such invertible partner exists for the mixed reflection equation of the Aharony--Bergman--Jafferis--Maldacena (ABJM) spin chain~\cite{ABJM}. A second question then arises. Which singular pairs survive, and do their two-site blocks account for every homogeneous product that is chirally integrable at every chain length?

The mixed equation relates two orders of scattering at a boundary. The reflection equation was introduced to express this consistency~\cite{Cherednik,Sklyanin}. Its connection to boundary states was developed in integrable field theory~\cite{GhoshalZamolodchikov} and in the theory of integrable initial states and matrix product states in spin chains~\cite{PiroliPozsgayVernier,PozsgayPiroliVernier}. In planar ABJM theory the two-loop scalar-sector chain alternates between the fundamental representation of \(SU(4)\) and its dual~\cite{MinahanZarembo,BakRey}. In the construction of Ref.~\cite{LiuBaiShaoWu}, the SP matrix supplies a two-site block and the SNP matrix acts on an auxiliary line. An invertible auxiliary matrix could be passed through the repeated blocks and cancelled under the trace, yielding a chiral transfer-matrix identity on the periodic chain.

At \(N=4\), Liu, Bai, Shao and Wu found singular solutions at the fixed first spectral parameter \(u=-1\). They classified the four-site blocks by their trace and square, found a rank-one restriction at six sites, and tested the states from singular pairs at both lengths~\cite{LiuBaiShaoWu}. Liu and Wu~\cite{LiuWu} had already constructed the states \(\ket{A,\bar B}^{\otimes L}\) with \(A\ne B\) for every \(L\). Bai, Yang and Shao~\cite{BaiYangShao} obtained a rank obstruction in the related two-site \(KT\) equation with generic invertibility imposed. These results motivate treating singular auxiliary matrices directly and testing whether the known orbit of states is exhaustive.

Chiral and achiral boundary states obey different selection rules for Bethe overlaps~\cite{GomborBajnok}, which can be studied algebraically through \(KT\) relations~\cite{GomborPozsgay,GomborTwoSite}. In ABJM theory such overlaps occur in three-point functions of single-trace operators~\cite{WuYangThree}, correlators with determinant operators~\cite{YangJiangKomatsuWu,YangGiant}, and one-point functions in the presence of domain walls~\cite{KristjansenVuZarembo,GomborKristjansen} or monodromy defects~\cite{KristjansenShusharin}.

We answer both questions for the rational alternating chain in every dimension \(N\ge3\). Section~\ref{sec:2} proves the invertibility conjecture. Section~\ref{sec:3} classifies the singular pairs. At fixed \(u\), a nonzero pair exists only at \(u=-N/4\). There the SP matrix is \(K=ab^T\) with \(b^Ta=0\), and the SNP matrix is \(\tK(v)=f(v)aa^T\). Section~\ref{sec:4} shows independently that the same blocks exhaust the chirally integrable homogeneous two-site products. The six-site identity at \(z=0\), tested on triples of traceless matrices, already forces \(K\) to be rank one and square zero. Its image and kernel then give the identity at every length. Six sites are minimal even if shorter chains are tested at all spectral values. Appendix~\ref{sec:A} gives the four-site classification.

\section{The mixed reflection equation and the invertibility conjecture}\label{sec:2}

Let \(e_i\) be a basis of \(V=\C^N\) and \(e^i\) its dual basis. We write \(K(u):V\to V\) for the SP reflection and \(\tK(v):V^*\to V\) for the SNP reflection, following Ref.~\cite{LiuBaiShaoWu}. Examples of SP boundary matrices occur in vertex models~\cite{deVegaGonzalezRuiz}. SNP reflection and the two types of boundary in open spin chains are treated in Refs.~\cite{Doikou,ArnaudonEtAl}.

The bulk matrix for two like representations is \(R\), and that for opposite representations is \(\bR\). We use the rational alternating-chain matrices of Ref.~\cite{MinahanZarembo} in the sign convention of Ref.~\cite{LiuBaiShaoWu},
\begin{equation}
 R(s)=s\Id+P,\qquad \bR(s)=-\bigl(s+N/2\bigr)\Id+C .
 \label{2.1}
\end{equation}
Here \(P\) interchanges two fundamental or two dual factors. For \(p\in V\) and \(q\in V^*\), the contraction \(C\) acts by
\begin{equation}
 \Omega=\sum_{i=1}^N e_i\otimes e^i,\qquad C(p\otimes q)=q(p)\Omega .
 \label{2.2}
\end{equation}
We use the flip to transport operators from the reversed space order. With \(E_{ij}e_k=\delta_{jk}e_i\), one has \(P=\sum_{ij}E_{ij}\otimes E_{ji}\) and \(C=\sum_{ij}E_{ij}\otimes E_{ij}=P^{t_2}\) in the corresponding bases. All transposes are algebraic. In particular \(P^2=\Id\), and evaluation on \(\Omega\) gives \(C^2=NC\) and \(\rank C=1\).

\begin{figure}[!htbp]
\centering
\includegraphics[width=.73\linewidth]{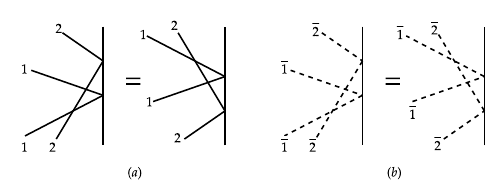}
\caption{Two SP reflections. Panel (a) gives \eqref{2.3} and panel (b) its dual. The labels \(1,2\) identify the two tensor factors. Solid lines carry \(V\), dashed lines carry \(V^*\), and the vertical line is the boundary. From Ref.~\cite{LiuBaiShaoWu}.}
\label{fig:1}
\end{figure}

\begin{figure}[!htbp]
\centering
\includegraphics[width=.73\linewidth]{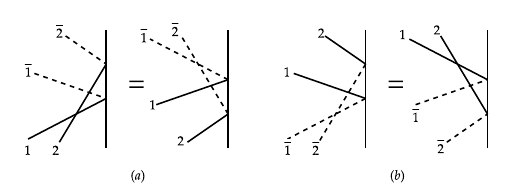}
\caption{Two SNP reflections. Read panel (a) from top to bottom. The barred labels \(\bar{1},\bar{2}\) denote the incoming dual spaces and \(1,2\) the outgoing fundamental spaces in \eqref{2.4}. Panel (b) exchanges the representations. From Ref.~\cite{LiuBaiShaoWu}.}
\label{fig:2}
\end{figure}

\begin{figure}[!htbp]
\centering
\includegraphics[width=.40\linewidth]{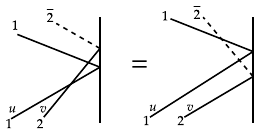}
\caption{The mixed SP--SNP equation~\eqref{2.5}, read from top to bottom. Line \(1\) stays in \(V\). Line \(2\) goes from \(V^*\) to \(V\), reflecting before both bulk scatterings on the left and after both on the right. From Ref.~\cite{LiuBaiShaoWu}.}
\label{fig:3}
\end{figure}

Figures~\ref{fig:1}--\ref{fig:3} are reproduced without alteration from Liu, Bai, Shao and Wu~\cite{LiuBaiShaoWu} under the \href{https://creativecommons.org/licenses/by/4.0/}{CC BY 4.0 license}. For two fundamental lines, figure~\ref{fig:1}(a) gives the SP equation of Ref.~\cite{LiuBaiShaoWu},
\begin{equation}
 R_{12}(u-v)K_1(u)R_{21}(u+v)K_2(v)
 =K_2(v)R_{12}(u+v)K_1(u)R_{21}(u-v).
 \label{2.3}
\end{equation}

The subscript on \(K_1\) or \(K_2\) identifies the tensor factor on which the reflection acts. If both reflections take \(V^*\) to \(V\), the bulk scattering between the two reflections involves unlike representations. Figure~\ref{fig:2} gives the SNP equation
\begin{equation}
 R_{12}(u-v)\tK_1(u)\bR_{21}(u+v)\tK_2(v)
 =\tK_2(v)\bR_{12}(u+v)\tK_1(u)R_{21}(u-v).
 \label{2.4}
\end{equation}

Equation~\eqref{2.3} acts on \(V\otimes V\), whereas \eqref{2.4} maps \(V^*\otimes V^*\) to \(V\otimes V\). For one reflection of each type, start in \(V\otimes V^*\). Reflecting the second line first makes both bulk scatterings of type \(R\). Reflecting it last makes both of type \(\bR\). The equality of amplitudes in figure~\ref{fig:3} is the mixed equation of Liu, Bai, Shao and Wu~\cite{LiuBaiShaoWu},
\begin{equation}
 R_{12}(u-v)K_1(u)R_{21}(u+v)\tK_2(v)
 =\tK_2(v)\bR_{12}(u+v)K_1(u)\bR_{21}(u-v).
 \label{2.5}
\end{equation}

We impose only the mixed equation~\eqref{2.5}, a map from \(V\otimes V^*\) to \(V\otimes V\). The entries of \(K(u)\) and \(\tK(v)\) are complex-valued meromorphic functions on connected open domains. We distinguish two problems. In the first, \(u\) and \(v\) vary independently. In the second, we fix \(u\) and write \(K\) for the prescribed matrix \(K(u)\), independent of \(v\). No extension in \(u\) is required.

At \(N=4\), Liu, Bai, Shao and Wu~\cite{LiuBaiShaoWu} conjectured that a nonzero SP matrix rules out a generically invertible SNP matrix. Their comparison of the irreducible summands of \(V\otimes V\) and \(V\otimes V^*\) motivates the conjecture. We take partial traces for arbitrary \(K\).

\begin{theorem}\label{1}
Let \(N\ge3\). For independent \(u,v\), equation~\eqref{2.5} with \(K(u)\not\equiv0\) implies \(\det\tK(v)\equiv0\). The same holds at fixed \(u\) if \(K\ne0\) and \eqref{2.5} holds meromorphically in \(v\).
\end{theorem}

\begin{proof}
Fix \(u\) and write \(\tK=\tK(v)\). We use \(K_1=K\otimes\Id\), \(K_2=\Id\otimes K\) and \(\tK_2=\Id\otimes\tK\). Since \(PK_1P=K_2\) and \(CK_1\Omega=\sum_i e^i(Ke_i)\Omega=(\tr K)\Omega\), the two bulk products in \eqref{2.5} expand as
\begin{equation}
\begin{aligned}
 &R_{12}(u-v)K_1R_{21}(u+v)\\
 &\quad=(u^2-v^2)K_1+(u-v)K_1P+(u+v)PK_1+K_2,\\
 &\bR_{12}(u+v)K_1\bR_{21}(u-v)\\
 &\quad=\bigl((u+N/2)^2-v^2\bigr)K_1-(u+v+N/2)K_1C\\
 &\qquad{}-(u-v+N/2)CK_1+(\tr K)C .
\end{aligned}
\label{2.6}
\end{equation}
For example, the matrix units in \(P\) and \(C\) give
\[
 \tr_1(K_1P)=\sum_{ij}K_{ji}E_{ji}=K,\qquad
 \tr_1(K_1C)=\sum_{ij}K_{ji}E_{ij}=K^T .
\]
Cyclicity in the first factor gives the same answers for \(PK_1\) and \(CK_1\). In the second trace only \(i=j\) survives, leaving \(K\sum_i E_{ii}\) or \(\sum_i E_{ii}K\). Thus
\[
\setlength{\arraycolsep}{6pt}
\renewcommand{\arraystretch}{1.13}
\begin{array}{c|ccccccc}
 &K_1&K_2&K_1P&PK_1&K_1C&CK_1&C\\ \hline
 \tr_1&(\tr K)\Id&NK&K&K&K^T&K^T&\Id\\
 \tr_2&NK&(\tr K)\Id&K&K&K&K&\Id
\end{array}
\]
In the second row the terms \((\tr K)\Id\) cancel on subtraction, giving
\begin{equation}
\begin{aligned}
 &\tr_2\!\left[R_{12}(u-v)K_1R_{21}(u+v)\right]
 -\tr_2\!\left[\bR_{12}(u+v)K_1\bR_{21}(u-v)\right]\\
 &\quad=\bigl[N\bigl(u^2-(u+N/2)^2\bigr)+4u+N\bigr]K\\
 &\quad=-(N^2-4)(u+N/4)K .
\end{aligned}
\label{2.7}
\end{equation}
Wherever \(\tK\) is invertible, \eqref{2.5} identifies the two products in \eqref{2.6} by a change of basis on the second factor. Their second partial traces must agree. For \(N\ge3\) and \(K\ne0\), equation~\eqref{2.7} forces \(u=-N/4\). With independent parameters, generic invertibility would then give \(K(u)=0\) at every regular \(u\ne-N/4\), hence \(K(u)\equiv0\).

At \(u=-N/4\) we adapt the rank comparison of Bai, Yang and Shao~\cite{BaiYangShao}. Both products in \eqref{2.6} contain \((N^2/16-v^2)K_1\). Subtracting it preserves the intertwining relation because \(K_1\) acts on the first factor. The remaining terms of the second product have image in \(\operatorname{span}\{\Omega,K_1\Omega\}\). Thus wherever \(\tK\) is invertible,
\[
 \rank\!\left[(u-v)K_1P+(u+v)PK_1+K_2\right]\le2 .
\]
Under generic invertibility all \(3\times3\) minors vanish on an open set. They are polynomials in \(v\), so the bound holds even at \(v=N/4\), without evaluating \(\tK\) there. At this value, right multiplication by \(P\) gives
\begin{equation}
 \bigl(-\tfrac N2 K_1P+K_2\bigr)P
 =-\tfrac N2 K_1+PK_1
 =\bigl(P-\tfrac N2\Id\bigr)K_1 .
 \label{2.8}
\end{equation}
Since \(P^2=\Id\) and \(N\ge3\), \(P-\tfrac N2\Id\) is invertible. The rank in \eqref{2.8} is therefore \(N\rank K>2\), a contradiction.
\end{proof}

For \(N=4\) the exceptional value is \(u=-1\). Setting \(s=-1-v\) gives \(u+v=-s-2\), so \(K\) and \(\tK(-1-s)\) obey the chiral two-site operator equation of Ref.~\cite{BaiYangShao}. Theorem~\ref{1} leaves open which singular matrices solve it.

\section{Classification of the singular solutions}\label{sec:3}

The right-hand side of \eqref{2.5} takes values in \(V\otimes\im\tK(v)\). Testing the left-hand side against covectors that vanish on \(\im\tK(v)\) determines how \(K\) acts on this image. The contraction \(C\) then gives a rank bound that explains the rank-one blocks observed at \(N=4\) in Ref.~\cite{LiuBaiShaoWu}.

\begin{theorem}\label{2}
Let \(N\ge3\) and fix \(u\). A pair \(K\ne0\), \(\tK(v)\not\equiv0\) solves \eqref{2.5} meromorphically in \(v\) if and only if
\begin{equation}
 u=-N/4,\qquad K=ab^T,\qquad b^Ta=0,\qquad \tK(v)=f(v)aa^T .
 \label{3.1}
\end{equation}
Here \(a,b\in\C^N\) are nonzero columns independent of \(v\), and \(f\not\equiv0\) is meromorphic. Wherever \(f(v)\) is finite and nonzero, \(\tK(v)\) is symmetric of rank one and \(\im\tK(v)=\im K\).
\end{theorem}

\begin{proof}
Write \(\tK=\tK(v)\) at a generic regular \(v\). By theorem~\ref{1}, \(0<\rank\tK<N\). Choose \(0\ne q\in V^*\) with \(q\tK=0\). For every \(y\in\im\tK\) and \(p\in V\), equation~\eqref{2.5} gives
\[
 (\Id\otimes q)R_{12}(u-v)K_1R_{21}(u+v)(p\otimes y)=0 .
\]
In \eqref{2.6} the first term drops out because \(q(y)=0\). The other three give
\begin{equation}
 (u-v)q(p)Ky+(u+v)q(Kp)y+q(Ky)p=0 .
 \label{3.2}
\end{equation}
We may exclude \(v=u,-u,-u-1\). Setting \(p=y\) gives \((u+v+1)q(Ky)y=0\), hence \(q(Ky)=0\). Now choose \(p\) with \(q(p)=1\). Then
\[
 Ky=-\frac{u+v}{u-v}\,q(Kp)y \qquad (y\in\im\tK).
\]
Denote this common eigenvalue by \(\lambda\). Since \(\im\tK\ne0\), it is independent of the chosen \(p,q\). Substitution in \eqref{3.2} for arbitrary \(p\) gives
\begin{equation}
 K\tK=\lambda\tK,\qquad
 qK=-\frac{u-v}{u+v}\lambda q\quad\text{for every }q\text{ with }q\tK=0 .
 \label{3.3}
\end{equation}
Both \(\lambda\) and \(-\frac{u-v}{u+v}\lambda\) are eigenvalues of the fixed matrix \(K\). If \(u\ne0\) and \(\lambda\ne0\), their ratio fixes \(v\) uniquely. The spectrum is finite, so \(\lambda=0\) for generic \(v\) when \(u\ne0\).

At \(u=0\) the two eigenvalues coincide. Every covector annihilating \(\im\tK\) then annihilates \(\im(K-\lambda\Id)\). By \eqref{3.3},
\[
 \im(K-\lambda\Id)\subseteq\im\tK\subseteq\ker(K-\lambda\Id),
 \qquad (K-\lambda\Id)^2=0,\qquad \tr K=N\lambda .
\]
To determine \(\lambda\), take the first partial trace of \eqref{2.5}. For general \(u\), the first row of the trace table gives
\[
\begin{aligned}
 &(u^2-v^2)(\tr K)\tK+(2u+N)K\tK\\
 &\quad=\bigl((u+N/2)^2-v^2+1\bigr)(\tr K)\tK-(2u+N)\tK K^T .
\end{aligned}
\]
Collecting terms yields
\begin{equation}
 (2u+N)(K\tK+\tK K^T)=\bigl[1+N(u+N/4)\bigr](\tr K)\tK .
 \label{3.4}
\end{equation}
At \(u=0\), substitute \(K\tK=\lambda\tK\) and \(\tr K=N\lambda\). Multiplying the resulting equality once more by \(K^T-\lambda\Id\) gives
\[
 \tK(K^T-\lambda\Id)=(N^2/4-1)\lambda\tK,\qquad
 0=\tK(K^T-\lambda\Id)^2=\bigl[(N^2/4-1)\lambda\bigr]^2\tK .
\]
Since \(N\ge3\) and \(\tK\ne0\), here too \(\lambda=0\). Thus \(K\tK=0\) for generic \(v\) at every fixed \(u\). Also, \(q\tK=0\) implies \(qK=0\) by \eqref{3.3}. The common kernel of all these covectors is \(\im\tK\), so
\begin{equation}
 \im K\subseteq\im\tK\subseteq\ker K,\qquad K^2=0,\quad K\tK=0,\quad \tr K=0 .
 \label{3.5}
\end{equation}

We now allow arbitrary \(p\in V\) and \(q\in V^*\). Apply \eqref{2.5} to \(p\otimes q\) and use \eqref{2.6}. The terms containing \(K\tK q\) or \(\tr K\) vanish by \eqref{3.5}. Since \(u^2-(u+N/2)^2=-N(u+N/4)\), the remaining terms give
\begin{equation}
\begin{aligned}
 0={}&-N(u+N/4)Kp\otimes\tK q+(u+v)\tK q\otimes Kp\\
 &+(u+v+N/2)q(p)(K\otimes\tK)\Omega\\
 &+(u-v+N/2)q(Kp)\tK_2\Omega .
\end{aligned}
\label{3.6}
\end{equation}
Choose \(0\ne p\in\ker K\) and \(q(p)=1\). As \(u+v+N/2\ne0\) at generic \(v\), we get
\[
 0=(K\otimes\tK)\Omega
   =\sum_{i,j,k} K_{ik}\tK_{jk}\, e_i\otimes e_j,
 \qquad K\tK^T=0 .
\]
Now \(\tK_2CK_1(p\otimes q)=q(Kp)\tK_2\Omega\), so \eqref{3.6} becomes
\begin{equation}
 \bigl[(u+v)P-N(u+N/4)\Id\bigr](K\otimes\tK)
       +(u-v+N/2)\tK_2CK_1=0 .
 \label{3.7}
\end{equation}
The bracket is invertible for \(u+v\ne\pm N(u+N/4)\) because \(P^2=\Id\). Hence at generic \(v\)
\[
 1\le\rank K\,\rank\tK=\rank(K\otimes\tK)
 \le\rank C=1 .
\]
Both matrices have rank one and their images coincide by \eqref{3.5}.

Choose a fixed \(a\) spanning \(\im K\). Every column of \(K\) is a multiple of \(a\), so \(K=ab^T\) for a fixed column \(b\). From \(K^2=(b^Ta)K=0\) we have \(b^Ta=0\). Since \(\im\tK=\C a\), \(P\) acts as the identity on \(\im(K\otimes\tK)=\C(a\otimes a)\). Take \(b^Tp=1\) and \(q(a)=1\) in \eqref{3.7}. This gives
\[
 (u-v+N/2)\tK_2\Omega
 =\bigl[N(u+N/4)-(u+v)\bigr]a\otimes\tK q .
\]
For generic \(v\) the left coefficient is nonzero and \(\tK q\in\C a\). Hence for some scalar \(f(v)\),
\[
 \tK_2\Omega=\sum_i e_i\otimes\tK e^i=f(v)a\otimes a,\qquad
 \tK e^i=f(v)a_i a .
\]
These columns give \(\tK(v)=f(v)aa^T\). Taking \(a_i\ne0\) gives \(f(v)=\tK_{ii}(v)/a_i^2\), so the equality extends meromorphically.

Conversely, let \(K=ab^T\), \(\tK=f(v)aa^T\) and \(b^Ta=0\). Then \(K\tK=K\tK^T=0\) and \(\tr K=0\). For arbitrary \(p,q\), direct multiplication gives
\[
 P(K\otimes\tK)(p\otimes q)=\tK_2CK_1(p\otimes q)
 =f(v)(b^Tp)q(a)\,a\otimes a .
\]
Substitution in \eqref{2.6} now gives the full difference
\begin{equation}
\begin{aligned}
 &R_{12}(u-v)K_1R_{21}(u+v)\tK_2-\tK_2\bR_{12}(u+v)K_1\bR_{21}(u-v)\\
 &\quad=\bigl[-N(u+N/4)+(u+v)+(u-v+N/2)\bigr](K\otimes\tK)\\
 &\quad=-(N-2)(u+N/4)(K\otimes\tK).
\end{aligned}
\label{3.8}
\end{equation}
For a nonzero pair and \(N\ge3\) this vanishes identically in \(v\) precisely at \(u=-N/4\), proving both directions.
\end{proof}

At \(u=-N/4\), the bulk arguments \(u-v,u+v\) are related by \(s\mapsto-s-N/2\). For \(g\in\GL(V)\), the change \(K\mapsto gKg^{-1}\), \(\tK\mapsto g\tK g^T\) preserves \eqref{2.5}. Indeed \(P\) commutes with \(g\otimes g\), and \(\Omega\) and the pairing in \eqref{2.2} are invariant under the fundamental and dual actions. Since \(b^Ta=0\), choose \(e_1=a\), complete it to a basis of \(\ker b^T\) with \(e_3,\ldots,e_N\), and choose \(e_2\) with \(b^Te_2=1\). Then \(Ke_j=\delta_{2j}e_1\), giving the normal form
\[
 K=E_{12},\qquad \tK(v)=f(v)E_{11}.
\]

\begin{corollary}\label{3}
For \(N\ge3\), the mixed equation in two independent meromorphic spectral variables holds identically if and only if \(K(u)\equiv0\) or \(\tK(v)\equiv0\).
\end{corollary}

\begin{proof}
If \(\tK(v)\not\equiv0\), every regular \(u\) with \(K(u)\ne0\) must equal \(-N/4\) by theorem~\ref{2}. Each entry of \(K(u)\) thus vanishes on an open set and hence identically. Conversely, either zero matrix makes both sides of \eqref{2.5} vanish.
\end{proof}

The dimension restriction is sharp. At \(N=2\) the right-hand side of \eqref{2.7} vanishes, \(P-\Id\) has rank one, and the factor \(N^2/4-1\) following \eqref{3.4} is zero. The self-duality of the fundamental representation of \(\mathrm{SL}_2\) gives an invertible example~\cite{ArnaudonEtAl}. Take
\[
 \varepsilon=\begin{pmatrix}0&1\\-1&0\end{pmatrix}:V^*\to V,\qquad
 \varepsilon_2=\Id\otimes\varepsilon .
\]
Since \(\varepsilon q=q(e_2)e_1-q(e_1)e_2\), we have
\[
 \varepsilon_2 C(p\otimes q)
 =q(p)(e_2\otimes e_1-e_1\otimes e_2)
 =p\otimes\varepsilon q-\varepsilon q\otimes p .
\]
Thus \(\varepsilon_2 C\varepsilon_2^{-1}=\Id-P\), possible only for \(N=2\) since \(\rank C=1\) and \(\rank(\Id-P)=N(N-1)/2\). It follows that \(\varepsilon_2\bR(s)=-R(s)\varepsilon_2\). For \(K=\Id_2\) we get
\[
 \varepsilon_2\bR_{12}(u+v)\bR_{21}(u-v)
 =R_{12}(u+v)R_{21}(u-v)\varepsilon_2
 =R_{12}(u-v)R_{21}(u+v)\varepsilon_2 ,
\]
where the last step uses commutativity of polynomials in \(P\). Thus \(K=\Id_2\), \(\tK=\varepsilon\) gives an invertible pair. Equation~\eqref{3.8} also gives singular pairs \(K=ab^T\), \(\tK=aa^T\) with \(b^Ta=0\) for every \(u\), for example \(K=E_{12}\), \(\tK=E_{11}\). In either example, multiplying \(K\) by any nonzero meromorphic function of \(u\) and \(\tK\) by any such function of \(v\) preserves \eqref{2.5}.

\section{Classification of chiral two-site product states}\label{sec:4}

The auxiliary matrix in theorem~\ref{2} is singular, so we cannot cancel it under the periodic trace. We now start with an arbitrary numerical matrix \(K\in\End(V)\), without assuming that it solves a reflection equation.

\subsection{Transfer matrices and the classification theorem}\label{sec:4.1}

Let \(L\) count the two-site blocks, so the chain has \(2L\) physical sites and state space \((V\otimes V^*)^{\otimes L}\). With auxiliary spaces \(0\) and \(\bar 0\) in \(V\) and \(V^*\), the fundamental and dual transfer matrices are
\begin{equation}
\begin{aligned}
 \tau_L(z)&=\tr_0\!\left[R_{01}(z)\bR_{02}(z)\cdots
                         R_{0,2L-1}(z)\bR_{0,2L}(z)\right],\\
 \btau_L(z)&=\tr_{\bar 0}\!\left[\bR_{\bar 0,1}(z)R_{\bar 0,2}(z)\cdots
                         \bR_{\bar 0,2L-1}(z)R_{\bar 0,2L}(z)\right].
\end{aligned}
\label{4.1}
\end{equation}
The mixed Yang--Baxter relations for \eqref{2.1} give the commuting transfer matrices of the rational alternating chain~\cite{MartinsMixed,RibeiroMartinsMixed,MinahanZarembo}. We associate to \(K\) the two-site block
\[
 \ket{K}=\sum_{i,j}K_{ij}\,e_i\otimes e^j .
\] Following the chiral condition for the ABJM chain~\cite{LiuWu}, we call its repeated product chirally integrable at length \(2L\) if
\begin{equation}
 \tau_L(z)\ket{K}^{\otimes L}=\btau_L(-z-N/2)\ket{K}^{\otimes L}
 \qquad\text{for every }z\in\C .
 \label{4.2}
\end{equation}
The transfer-matrix parameter \(z\) is independent of \(u,v\) in \eqref{2.5}.

\begin{theorem}\label{4}
Let \(N\ge3\) and \(0\ne K\in\End(V)\). The following conditions are equivalent.
\begin{enumerate}[label=\textup{(\roman*)}]
\item The identity \eqref{4.2} holds for every \(L\ge1\) and every \(z\in\C\).
\item On six sites, \(\tau_3(0)\ket{K}^{\otimes3}=\btau_3(-N/2)\ket{K}^{\otimes3}\).
\item \(\rank K=1\) and \(K^2=0\).
\item At \(u=-N/4\), the given \(K\) solves \eqref{2.5} with some meromorphic \(\tK(v)\not\equiv0\).
\end{enumerate}
\end{theorem}

To evaluate the auxiliary trace~\cite{PozsgayPiroliVernier}, contract each pair of physical sites with a test matrix \(F\in\End(V)\) by the linear rule
\[
 e_i\otimes e^j\longmapsto F_{ji},\qquad
 \ket K\longmapsto\sum_{i,j}K_{ij}F_{ji}=\tr(FK).
\]

\begin{lemma}\label{5}
For a single pair define the two auxiliary matrices
\begin{equation}
\begin{aligned}
 \cA_z(F)&=-z(z+N/2)\tr(FK)\Id+zFK-(z+N/2)KF+(\tr F)K,\\
 \cB_z(F)&=-z(z+N/2)\tr(FK)\Id+zFK-(z+N/2)KF+(\tr K)F .
\end{aligned}
\label{4.3}
\end{equation}
At fixed \(L,z\), the vector equality in \eqref{4.2} is equivalent to
\begin{equation}
 \tr\!\left[\cA_z(F_1)\cdots\cA_z(F_L)\right]
 =\tr\!\left[\cB_z(F_L)\cdots\cB_z(F_1)\right]
 \label{4.4}
\end{equation}
for every \(F_1,\ldots,F_L\in\End(V)\).
\end{lemma}

\begin{proof}
Apply the bulk operators to the auxiliary space and the block \(\ket K\), then test the two physical sites against \(F\). The identity gives \(\tr(FK)\Id\). Operators on the first site multiply \(K\) on the left, and those on the second multiply it by their transpose on the right. Thus \(P_{01}\) and \(C_{02}\) give, respectively,
\[
 \sum_{ij}E_{ij}\tr(FE_{ji}K)=KF,\qquad
 \sum_{kl}E_{kl}\tr(FKE_{lk})=FK .
\]
For \(P_{01}C_{02}\) the component \(\tr(FE_{ji}KE_{lk})\) multiplies \(E_{ij}E_{kl}\), and for \(C_{02}P_{01}\) it multiplies \(E_{kl}E_{ij}\). The two sums are
\[
 \sum_{ijl}E_{il}K_{il}F_{jj}=(\tr F)K,\qquad
 \sum_{kij}E_{kj}F_{kj}K_{ii}=(\tr K)F .
\]
Expanding \(R_{01}(z)\bR_{02}(z)\) and \(\bR_{02}(z)R_{01}(z)\) therefore gives \(\cA_z(F)\) and \(\cB_z(F)\), respectively.

Auxiliary transposition exchanges \(P\) and \(C\). Thus \(R_{0j}(z)^{t_0}=\bR_{\bar0,j}(-z-N/2)\) at odd sites and \(\bR_{0j}(z)^{t_0}=R_{\bar0,j}(-z-N/2)\) at even sites. Entries on distinct physical sites commute, so transposition reverses the order of factors under the auxiliary trace. Hence \(\btau_L(-z-N/2)\) is the trace of \(\bR_{0,2L}(z)R_{0,2L-1}(z)\cdots\bR_{02}(z)R_{01}(z)\). Testing the successive pairs against \(F_1,\ldots,F_L\) gives \eqref{4.4}. Conversely, \(F=E_{ji}\) sends \(e_k\otimes e^\ell\) to \(\delta_{ik}\delta_{j\ell}\). Choosing a matrix unit on each pair recovers every component of \eqref{4.2}.
\end{proof}

\subsection{Proof of the classification theorem}\label{sec:4.2}

Condition (i) of theorem~\ref{4} gives (ii) at \(L=3\), \(z=0\). For the ABJM chain, Liu, Bai, Shao and Wu found a rank-one restriction from the six-site equations~\cite{LiuBaiShaoWu}.

Assume (ii) for \(N\ge3\). For \(\tr F=0\), equation~\eqref{4.3} gives
\[
 \cA_0(F)=-\tfrac N2 KF,\qquad
 \cB_0(F)=-\tfrac N2\left(K-\tfrac{2\tr K}{N}\Id\right)F .
\]
Cancelling \((-N/2)^3\) in \eqref{4.4} gives, for all traceless \(F_1,F_2,F_3\),
\begin{equation}
 \tr(KF_1KF_2KF_3)=
 \tr\!\left[
 \left(K-\tfrac{2\tr K}{N}\Id\right)F_3
 \left(K-\tfrac{2\tr K}{N}\Id\right)F_2
 \left(K-\tfrac{2\tr K}{N}\Id\right)F_1\right].
 \label{4.5}
\end{equation}

By simultaneous conjugation we may take \(K\) upper triangular. Set \(F_1=E_{ij}\), \(F_2=E_{ji}\) with \(i\ne j\) and take \(F_3\) diagonal and traceless. Since \(E_{ij}KE_{ji}=K_{jj}E_{ii}\),
\[
 \tr(KE_{ij}KE_{ji}KF_3)
 =K_{jj}(KF_3K)_{ii}
 =K_{jj}K_{ii}^2(F_3)_{ii}.
\]
On the right of \eqref{4.5}, cyclicity puts the tests in the order \(E_{ji},E_{ij},F_3\). Since \(K-\tfrac{2\tr K}{N}\Id\) is also upper triangular, the same calculation with \(i,j\) interchanged gives
\begin{equation}
 K_{ii}^2K_{jj}(F_3)_{ii}
 =\left(K_{jj}-\tfrac{2\tr K}{N}\right)^2
  \left(K_{ii}-\tfrac{2\tr K}{N}\right)(F_3)_{jj}.
 \label{4.6}
\end{equation}
Choose \(k\) distinct from \(i,j\). Taking \(F_3=E_{ii}-E_{kk}\) and then \(F_3=E_{jj}-E_{kk}\) gives
\[
 K_{ii}^2K_{jj}=0,\qquad
 \left(K_{jj}-\tfrac{2\tr K}{N}\right)^2
 \left(K_{ii}-\tfrac{2\tr K}{N}\right)=0
 \qquad(i\ne j).
\]
The first equality allows at most one nonzero diagonal entry. Since \(N\ge3\), we can take \(K_{ii}=K_{jj}=0\) with \(i\ne j\) in the second equality. This gives \((\tr K)^3=0\). The remaining diagonal entry also vanishes, so \(K\) is nilpotent.

With \(\tr K=0\), equation~\eqref{4.5} reduces to
\[
 \tr(KF_1KF_2KF_3)=\tr(KF_3KF_2KF_1).
\]
The factors \(KF_j\) range independently over all maps into \(\im K\), since
\begin{equation}
 K\mathfrak{sl}(V)=K\End(V)=\operatorname{Hom}(V,\im K).
 \label{4.7}
\end{equation}
For the first equality, choose a basis with \(e_1\in\ker K\). Since \(KE_{11}=0\), we have
\[
 K\bigl(F-(\tr F)E_{11}\bigr)=KF,\qquad
 \tr\bigl(F-(\tr F)E_{11}\bigr)=0 .
\]
For the second equality, lift each column of a map into \(\im K\) through \(K\).

If \(\rank K\ge2\), choose a basis with \(e_1,e_2\in\im K\). By \eqref{4.7} we may take \(KF_1=E_{11}\), \(KF_2=E_{12}\) and \(KF_3=E_{21}\). Reversal changes the trace, since
\[
 \tr(E_{11}E_{12}E_{21})=1,\qquad
 \tr(E_{21}E_{12}E_{11})=0 .
\]
This contradicts \eqref{4.5}, so \(K\ne0\) has rank one. Write \(K=ab^T\). Then \(b^Ta=\tr K=0\) and \(K^2=(b^Ta)K=0\), proving (iii).

Conversely, assume (iii) and write \(K=ab^T\). Since \(0=K^2=(b^Ta)K\) and \(K\ne0\), we have \(b^Ta=0\). For \(p\in\ker K\), equation~\eqref{4.3} gives
\[
 \cA_z(F)p=\cB_z(F)p
 =-(z+N/2)\bigl[z\tr(FK)p+(b^TFp)a\bigr].
\]
Taking \(p=a\) and using \(b^TFa=\tr(FK)\) shows that they preserve the flag
\begin{equation}
 0\subset\C a=\im K\subset\ker b^T=\ker K\subset V .
 \label{4.8}
\end{equation}
On \(\ker K/\im K\) the term along \(a\) vanishes. Both matrices act there by the scalar \(-z(z+N/2)\tr(FK)\). For the actions on \(\im K\) and \(V/\ker K\), use
\[
 Ka=0,\qquad KFa=\tr(FK)a,\qquad
 b^TK=0,\qquad b^TFK=\tr(FK)b^T .
\]
Multiplying \eqref{4.3} on the right by \(a\) and on the left by \(b^T\) gives, respectively,
\[
\begin{aligned}
 \cA_z(F)a=\cB_z(F)a&=-(z+1)(z+N/2)\tr(FK)a,\\
 b^T\cA_z(F)=b^T\cB_z(F)&=-z(z+N/2-1)\tr(FK)b^T .
\end{aligned}
\]
Pozsgay, Piroli and Vernier used the diagonal blocks of triangular auxiliary matrices to evaluate periodic traces and exhibited a singular rank-one intertwiner for the reference state of the homogeneous \(SU(N)\) chain~\cite{PozsgayPiroliVernier}. On each quotient of \eqref{4.8} the product of the scalar factors is unchanged by reversal, even if a factor vanishes. Summing the diagonal traces gives \eqref{4.4} for all tests at every \(L,z\). This proves (i) by lemma~\ref{5}. Finally, theorem~\ref{2} gives the equivalence of (iii) and (iv) at \(u=-N/4\), with \(\tK(v)=f(v)aa^T\) for \(f\not\equiv0\) meromorphic.

\begin{corollary}\label{6}
Let \(K\) satisfy the equivalent conditions of theorem~\ref{4}. Then \(\ket{K}^{\otimes L}\) is a common eigenvector of the two transfer matrices for all \(L\ge1\) and \(z\in\C\), with
\begin{gather}
 \Lambda_L^{(N)}(z)=[-(z+1)(z+N/2)]^L
 +(N-2)[-z(z+N/2)]^L+[-z(z+N/2-1)]^L ,\label{4.9}\\
 \tau_L(z)\ket{K}^{\otimes L}
 =\btau_L(-z-N/2)\ket{K}^{\otimes L}
 =\Lambda_L^{(N)}(z)\ket{K}^{\otimes L}.
 \label{4.10}
\end{gather}
\end{corollary}

The three quotients in \eqref{4.8} have dimensions \(1,N-2,1\). Thus
\[
 \tr[\cA_z(F_1)\cdots\cA_z(F_L)]
 =\tr[\cB_z(F_L)\cdots\cB_z(F_1)]
 =\Lambda_L^{(N)}(z)\prod_{j=1}^{L}\tr(F_jK).
\]
The product of traces is the contraction of \(\ket{K}^{\otimes L}\) against the same tests. Taking matrix units for the \(F_j\) recovers every component of \eqref{4.10}. Crossing exchanges the first and last terms of \eqref{4.9} and fixes the middle term, so \(\Lambda_L^{(N)}(-z-N/2)=\Lambda_L^{(N)}(z)\).

Equation~\eqref{4.9} is the reference-state eigenvalue with empty Bethe root sets in the mixed chain of Martins~\cite{MartinsMixed} and in the model of Ribeiro and Martins at trivial twist with the same crossing shift~\cite{RibeiroMartinsMixed}. Each mixed bulk factor in \eqref{4.1} contributes a minus sign relative to Martins' normalization, giving the factor \((-1)^L\).

\Needspace{13\baselineskip}
\subsection{Sharpness, geometry and the ABJM case}\label{sec:4.3}

The block \(K=\Id_N\) passes both shorter chain tests for every \(z\). Every test is a sum of a scalar matrix and a traceless matrix. On the identity, both local matrices in \eqref{4.3} equal \(N[\tfrac12-z(z+N/2)]\Id_N\). On a traceless \(F\) they give
\[
 \cA_z(F)=-\tfrac N2 F,\qquad \cB_z(F)=\tfrac N2 F .
\]
The one-factor traces agree. In the two-factor traces, a single traceless test paired with the identity gives zero. Two traceless tests give \(N^2\tr(F_1F_2)/4=N^2\tr(F_2F_1)/4\), proving the four-site identity by bilinearity. At six sites take \((F_1,F_2,F_3)=(E_{12},E_{23},E_{31})\) and \(z=0\). The two sides of \eqref{4.4} are
\[
 (-N/2)^3\tr(E_{12}E_{23}E_{31})=-(N/2)^3,\qquad
 (N/2)^3\tr(E_{31}E_{23}E_{12})=0 .
\]
Thus six is the shortest physical chain length for a criterion based on \eqref{4.2}, even if both shorter chains are tested at every spectral value. Appendix~\ref{sec:A} classifies all blocks passing the four-site test.

Traces of matrix words generate the polynomial invariants for simultaneous conjugation~\cite{ProcesiMatrixInvariants}. For periodic matrix product tensors of auxiliary dimension \(N\), equality at all block lengths \(1\le L\le N^2\) suffices for equality at every length~\cite{AcuavivaMPS}. In \eqref{4.4}, transposing the reversed product gives the two families \(\cA_z(F)\) and \(\cB_z(F)^T\) on a basis of tests. The general bound applies at each fixed \(z\). For the alternating chain, the single test at \(L=3\), \(z=0\) forces a nonzero block to have rank one and square zero. Theorem~\ref{4} then gives \eqref{4.2} for all \(L,z\).

The blocks in theorem~\ref{4} form the similarity orbit of \(E_{12}\), the minimal nonzero nilpotent orbit of \(\mathfrak{sl}_N(\C)\)~\cite{BeauvilleNilpotent}. Its closure adds the zero matrix, since \(\rank K\le1\) and \(K^2=0\) are closed conditions and nonzero scalar multiples of \(E_{12}\) approach zero. For \(a\ne0\), the covector \(b^T\ne0\) ranges over the punctured hyperplane \(b^Ta=0\). The pairs \((a,b)\) have dimension \(2N-1\). Scaling \(a\) and inversely scaling \(b\) describes all factorizations of the same block, so the orbit has dimension \(2N-2\). Its projectivization is the incidence flag variety~\cite{BenedettiEtAl}
\[
 \mathrm{Fl}(1,N-1;V)=
 \{([a],[b^T])\in\mathbb P(V)\times\mathbb P(V^*)\mid b^Ta=0\}.
\]
Indeed, the line \(\im K=\C a\) lies in the hyperplane \(\ker K=\ker b^T\). Conversely the line and hyperplane determine \(a\) and \(b^T\) up to independent scalings, hence \(K=ab^T\) up to scale.

At \(N=4\) the local slice is \(u=-1\), and the transfer-matrix crossing map is \(z\mapsto-z-2\). The representative \(E_{12}\) gives the state \(\ket{1,\bar2}^{\otimes L}\) of Liu and Wu~\cite{LiuWu}. The action of \((g\otimes g^{-T})^{\otimes L}\), \(g\in\GL(V)\), generates the full orbit. Its states factor over individual sites since \(\ket{ab^T}=a\otimes\sum_j b_j e^j\). By corollary~\ref{6}, each has the ABJM eigenvalue
\begin{equation}
 \Lambda_L^{(4)}(z)=[-(z+1)(z+2)]^L+2[-z(z+2)]^L+[-z(z+1)]^L .
 \label{4.11}
\end{equation}
This is the ABJM Bethe eigenvalue with all three root sets empty in the convention of Liu and Wu~\cite{LiuWu}. It also follows from the spectrum of Minahan and Zarembo~\cite{MinahanZarembo} by evaluating their vacuum eigenvalue at \(-z\) and multiplying by \((-1)^L\). Liu, Bai, Shao and Wu verified the states from singular pairs on four and six sites~\cite{LiuBaiShaoWu}. Theorem~\ref{4} shows that this orbit exhausts the chiral products of a single nonzero numerical two-site block.

Let \(Y^1,\ldots,Y^4\) denote the four complex scalar fields of ABJM theory and \(\operatorname{Tr}\) the colour trace. The state \(\ket{K}^{\otimes L}\) corresponds to the single-trace operator~\cite{MinahanZarembo,WuYangThree}
\begin{equation}
 \mathcal O_K=\operatorname{Tr}\!\left[
 \left(\sum_{i,j=1}^4 K_{ij}Y^iY^\dagger_j\right)^L\right],
 \qquad
 \mathcal O_{E_{12}}=\operatorname{Tr}\!\left[(Y^1Y^\dagger_2)^L\right].
 \label{4.12}
\end{equation}
For \(L\ge2\), symmetry of the coefficient tensor \(\prod_{r=1}^L K_{i_rj_r}\) in \(i_1,\ldots,i_L\) amounts to
\[
 K_{ij}K_{kl}-K_{kj}K_{il}=0
 \qquad(1\le i,j,k,l\le4).
\]
Indeed, the other \(L-2\) factors can all be chosen nonzero. Symmetry in \(j_1,\ldots,j_L\) gives the same minors. For \(K\ne0\) their vanishing is equivalent to \(\rank K=1\).

Write \(K=ab^T\). Contracting any \(i_r\) with any \(j_s\) gives a factor \(b^Ta\). Since \(K^2=(b^Ta)K\), the condition \(K^2=0\) is precisely the tracelessness of this tensor. Thus within the family \eqref{4.12}, theorem~\ref{4} identifies the products satisfying \eqref{4.2} at every length with the polarized \(1/3\)-BPS chiral primaries
\begin{equation}
 \mathcal O_{ab^T}=\operatorname{Tr}\!\left[
 \bigl((a\cdot Y)(b\cdot Y^\dagger)\bigr)^L\right],
 \qquad b^Ta=0 .
 \label{4.13}
\end{equation}
In the notation of Wu and Yang~\cite{WuYangThree}, \(n_i=a_i\) and \(\bar n^j=b_j\). Their bilinear constraint \(n\cdot\bar n=0\) is the incidence relation \(\im K\subset\ker K\).

For \(L\ge2\) the permutation \(P_{r,r+2}\) fixes the product, while \eqref{2.2} gives \(C_{r,r+1}\ket{K}^{\otimes L}=0\) even across adjacent blocks. Each local density of the planar two-loop Hamiltonian~\cite{MinahanZarembo,BakRey} therefore annihilates the state,
\[
 \bigl[2(\Id-P_{r,r+2})+P_{r,r+2}C_{r,r+1}
       +C_{r,r+1}P_{r,r+2}\bigr]\ket{K}^{\otimes L}=0 .
\]
The two-loop anomalous dimension vanishes, in agreement with \eqref{4.11}.

\section{Conclusion}\label{sec:5}

For \(N\ge3\), a nonzero pair of numerical mixed reflection matrices at fixed first parameter exists precisely at \(u=-N/4\). Every such pair has the form \(K=ab^T\), \(\tK(v)=f(v)aa^T\) with \(b^Ta=0\). With two independent spectral parameters the mixed equation forces one matrix to vanish identically.

On the periodic fundamental--dual chain the six-site identity at \(z=0\) detects exactly these blocks. Its cubic trace condition forces nilpotency and restricts the image of \(K\) to a line. The image and kernel then determine the transfer-matrix action at every length. This identifies the entire orbit of chiral homogeneous two-site products, including the ABJM case, and the identity block shows why both shorter lengths fail as a criterion. The classification concerns a single numerical two-site block. Constructions using fused blocks and internal auxiliary spaces occur in Refs.~\cite{LiuBaiShaoWu,BaiShaoProjection,BaiYangShao}.

\appendix
\section{Classification of the four-site solutions}\label{sec:A}

\begin{proposition}\label{7}
For $N\ge3$, the two-site identity holds for every block and every spectral value. The four-site vector difference is independent of $z$. The nonzero blocks satisfying the four-site identity are, up to similarity and nonzero scale, exactly the matrices in \eqref{A.3}.
\end{proposition}
\begin{proof}
By \eqref{4.3}, the difference \(\cA_z(F)-\cB_z(F)=(\tr F)K-(\tr K)F\) is traceless. This proves the two-site assertion by lemma~\ref{5}. For four sites we use
\[
 \cA_z(F)-\cA_0(F)=\cB_z(F)-\cB_0(F)
 =z[F,K]-z(z+N/2)\tr(FK)\Id .
\]
By cyclicity the products of two increments cancel in the difference of the traces. The scalar part of either increment multiplies a traceless difference, and \(\tr([F,K]K)=0\). Hence
\begin{align*}
 &\tr[\cA_z(F_1)\cA_z(F_2)]-\tr[\cB_z(F_2)\cB_z(F_1)]\\
 &\quad=\tr[\cA_0(F_1)\cA_0(F_2)]-\tr[\cB_0(F_2)\cB_0(F_1)]\\
 &\qquad{}-z(\tr K)\tr\bigl([F_1,K]F_2+F_1[F_2,K]\bigr).
\end{align*}
The last trace is \(\tr[F_1F_2,K]=0\). This proves spectral independence componentwise and recovers the short-chain reduction of Ref.~\cite{LiuBaiShaoWu} at \(N=4\).

At \(z=0\), substituting \(\cA_0(F)=-\tfrac N2 KF+(\tr F)K\) and \(\cB_0(F)=-\tfrac N2 KF+(\tr K)F\) gives
\begin{align*}
 \tr[\cA_0(F_1)\cA_0(F_2)]={}&\tfrac{N^2}{4}\tr(KF_1KF_2)+\tr(K^2)(\tr F_1)(\tr F_2)\\
 &-\tfrac N2\big[(\tr F_2)\tr(K^2F_1)+(\tr F_1)\tr(K^2F_2)\big],\\
 \tr[\cB_0(F_2)\cB_0(F_1)]={}&\tfrac{N^2}{4}\tr(KF_2KF_1)+(\tr K)^2\tr(F_2F_1)\\
 &-\tfrac N2(\tr K)\tr[K(F_2F_1+F_1F_2)] .
\end{align*}
The first terms agree by cyclicity. For all \(F_1,F_2\), the remaining condition is
\begin{equation}
\begin{aligned}
 0={}&\tr(K^2)(\tr F_1)(\tr F_2)
 -\tfrac N2\big[(\tr F_2)\tr(K^2F_1)+(\tr F_1)\tr(K^2F_2)\big]\\
 &+\tfrac N2(\tr K)\tr[K(F_1F_2+F_2F_1)]-(\tr K)^2\tr(F_1F_2).
\end{aligned}
\label{A.1}
\end{equation}
Putting \(F_2=\Id_N\) and collecting the coefficients gives
\[
 0=\big[\tfrac N2\tr(K^2)-(\tr K)^2\big]\tr F_1
     -\tfrac{N^2}{2}\tr(K^2F_1)+N(\tr K)\tr(KF_1).
\]
Since the trace pairing is nondegenerate,
\begin{equation}
 K^2=\frac{2\tr K}{N}\,K+
 \left(\frac{\tr(K^2)}{N}-\frac{2(\tr K)^2}{N^2}\right)\Id_N .
 \label{A.2}
\end{equation}
As in the \(N=4\) case of Liu, Bai, Shao and Wu~\cite{LiuBaiShaoWu}, we distinguish two cases. If \(\tr K\ne0\), substituting \eqref{A.2} into \eqref{A.1} and dividing by \(\tr K\) gives
\begin{align*}
 0={}&\tfrac{2\tr K}{N}(\tr F_1)(\tr F_2)-(\tr F_2)\tr(KF_1)-(\tr F_1)\tr(KF_2)\\
 &+\tfrac N2\tr[K(F_1F_2+F_2F_1)]-(\tr K)\tr(F_1F_2).
\end{align*}
Taking \(F_1=F_2=E_{ii}\) gives \((N-2)(K_{ii}-\tr K/N)=0\). For \(i\ne j\), taking \(F_1=E_{ii}\) and \(F_2=E_{ji}\) gives \((N/2-1)K_{ij}=0\). Since \(N\ge3\), \(K\) is scalar. Conversely, at \(z=0\) and \(K=(\tr K/N)\Id_N\), both four-site traces equal \(\tfrac14(\tr K)^2\tr(F_1F_2)\).

If \(\tr K=0\), equation~\eqref{A.2} reads \(K^2=\tr(K^2)\Id_N/N\). Substitution in \eqref{A.1} proves that this condition is sufficient as well. When \(\tr(K^2)\ne0\), the two roots of \(t^2=\tr(K^2)/N\) are distinct. The matrix is diagonalizable and the zero trace forces its two eigenvalues to have equal multiplicities. This case requires even \(N\). When \(K^2=0\), its Jordan blocks have sizes one and two, and their number of size two is \(\rank K\). Thus, up to similarity and nonzero scale, the complete list of nonzero four-site solutions is
\begin{equation}
 \begin{aligned}
 &\Id_N,\\
 &\diag(\Id_{N/2},-\Id_{N/2}) &&(N\ \text{even}),\\
 &\sum_{k=1}^{r}E_{2k-1,\,2k} &&(1\le r\le\lfloor N/2\rfloor).
 \end{aligned}
 \label{A.3}
\end{equation}
The second representative is traceless and squares to \(\Id_N\). Every matrix in the last family is traceless and squares to zero. Both cases satisfy \eqref{A.1}.
\end{proof}

For \(N=4\) the four-site representatives are \(\Id_4\), \(\diag(1,1,-1,-1)\), \(E_{12}+E_{34}\) and \(E_{12}\). Theorem~\ref{4} selects the orbit of \(E_{12}\) at six sites.

\providecommand{\href}[2]{#2}\begingroup\raggedright\endgroup

\end{document}